\documentclass[conference]{IEEEtran}
\IEEEoverridecommandlockouts

\usepackage{cite}
\usepackage{amsmath,amssymb,amsfonts}
\usepackage{algorithmic}
\usepackage{graphicx}
\usepackage{textcomp}
\usepackage{xcolor}

\usepackage{verbatim}
\usepackage{comment}
\usepackage{booktabs, multirow, makecell, xcolor, adjustbox}
\definecolor{rowgray}{gray}{0.95}
\usepackage{booktabs}
\usepackage{multirow}
\usepackage{makecell}
\def\BibTeX{{\rm B\kern-.05em{\sc i\kern-.025em b}\kern-.08em
    T\kern-.1667em\lower.7ex\hbox{E}\kern-.125emX}}

\usepackage{eso-pic}
\newcommand{\arxivIEEEinfo}{%
\AddToShipoutPictureFG*{%
\AtPageUpperLeft{\put(54,-17){\parbox[t]{504pt}{\fontsize{8}{9}\selectfont
\centering Accepted for publication in the 2026 IEEE Biomedical Circuits and Systems Conference (BioCAS).\\
Author accepted manuscript. \textcopyright\ 2026 IEEE. Personal use of this material is permitted.
}}}%
\AtPageLowerLeft{\put(54,16){\parbox[b]{504pt}{\fontsize{8}{9}\selectfont
For other uses, obtain IEEE permission. This includes advertising or promotional republication, inclusion in collective works, resale, redistribution via servers or mailing lists, and reuse of copyrighted components in other works.
}}}%
}}

\begin{document}

\title{A 65\,nm Sleep Monitoring IC with Integrated Multi-Modal Neural Interface and Mixed-\\Precision Deep Learning Accelerator}

\author{\IEEEauthorblockN
        {Yuhan~Hou\IEEEauthorrefmark{1},
        Yaqian~Xu\IEEEauthorrefmark{1},
        Xinyu~Chen\IEEEauthorrefmark{1},
        Savanna~Blade\IEEEauthorrefmark{1},
        He~Jia\IEEEauthorrefmark{1},
        Andrew~Abdel~Malak\IEEEauthorrefmark{1},\\
        Andrew~G.~Richardson\IEEEauthorrefmark{2},
        and~Xilin~Liu\IEEEauthorrefmark{1}
        }

\IEEEauthorblockA{
\IEEEauthorrefmark{1}Department of Electrical and Computer Engineering (ECE), University of Toronto, Toronto, ON, Canada\\
\IEEEauthorrefmark{2}Department of Neurosurgery, University of Pennsylvania, Philadelphia, PA, United States}}

\maketitle
\arxivIEEEinfo

\pagenumbering{Alph}

\begin{abstract}
Sleep modulation has shown promise for treating sleep disorders and enhancing memory consolidation, motivating low-power wearable devices for overnight sleep monitoring and real-time sleep staging.
This paper presents a multi-modal sleep monitoring IC integrating low-noise EEG and PPG front ends with a mixed-precision DL accelerator. A lightweight mixed-precision DL model, MS-EEGNet, is developed for sleep staging, particularly deep-sleep detection required for sleep modulation. Fabricated in 65\,nm CMOS technology, the IC integrates an EEG amplifier that achieves an input-referred noise of 0.9\,$\mu$Vrms over 0.5--70\,Hz, a PPG front end that provides a dynamic range of 95.9\,dB, and a DL accelerator that achieves a peak efficiency of 6.42\,TOPS/W.
The IC has been integrated into a miniature wearable device and validated in overnight sleep experiments. Measured results clearly show essential sleep-related patterns in both EEG and PPG signals. The quantized MS-EEGNet model successfully detects deep sleep with an average sensitivity of 95.59\% and a specificity of 90.76\% across four nights of custom recordings, yielding results comparable to those obtained on a public dataset.
Overall, this work demonstrates unique capabilities and robust performance, showing promise for enabling high-impact sleep monitoring and modulation applications.
\end{abstract}

\begin{IEEEkeywords}
Sleep monitoring, multi-modal neural interface, DL accelerator, sleep staging
\end{IEEEkeywords}

\section{Introduction}

Slow-wave activity (SWA) drives key restorative sleep functions, including  memory consolidation and glymphatic clearance. Deficits in SWA are implicated in insomnia, cognitive decline, and Alzheimer's disease~\cite{wilckens2018,wunderlin2020}.
Auditory sleep stimulation has emerged as a promising approach to address these deficits by delivering brief acoustic pulses phase-locked to ongoing slow oscillations to reinforce SWA~\cite{ngo2013}. However, its effectiveness requires reliable sleep monitoring and real-time sleep stage classification (commonly referred to as sleep staging), as stimulation delivered outside the target stage not only fails to enhance SWA but also risks disrupting sleep architecture.
Deep learning (DL) has become the preferred method for sleep staging given its superior accuracy and generalization capability~\cite{zhao2024,sun2023design,zhou2026fpga,xu2026inear}.

\begin{figure}[!t]
    \centering
    \includegraphics[width=\linewidth]{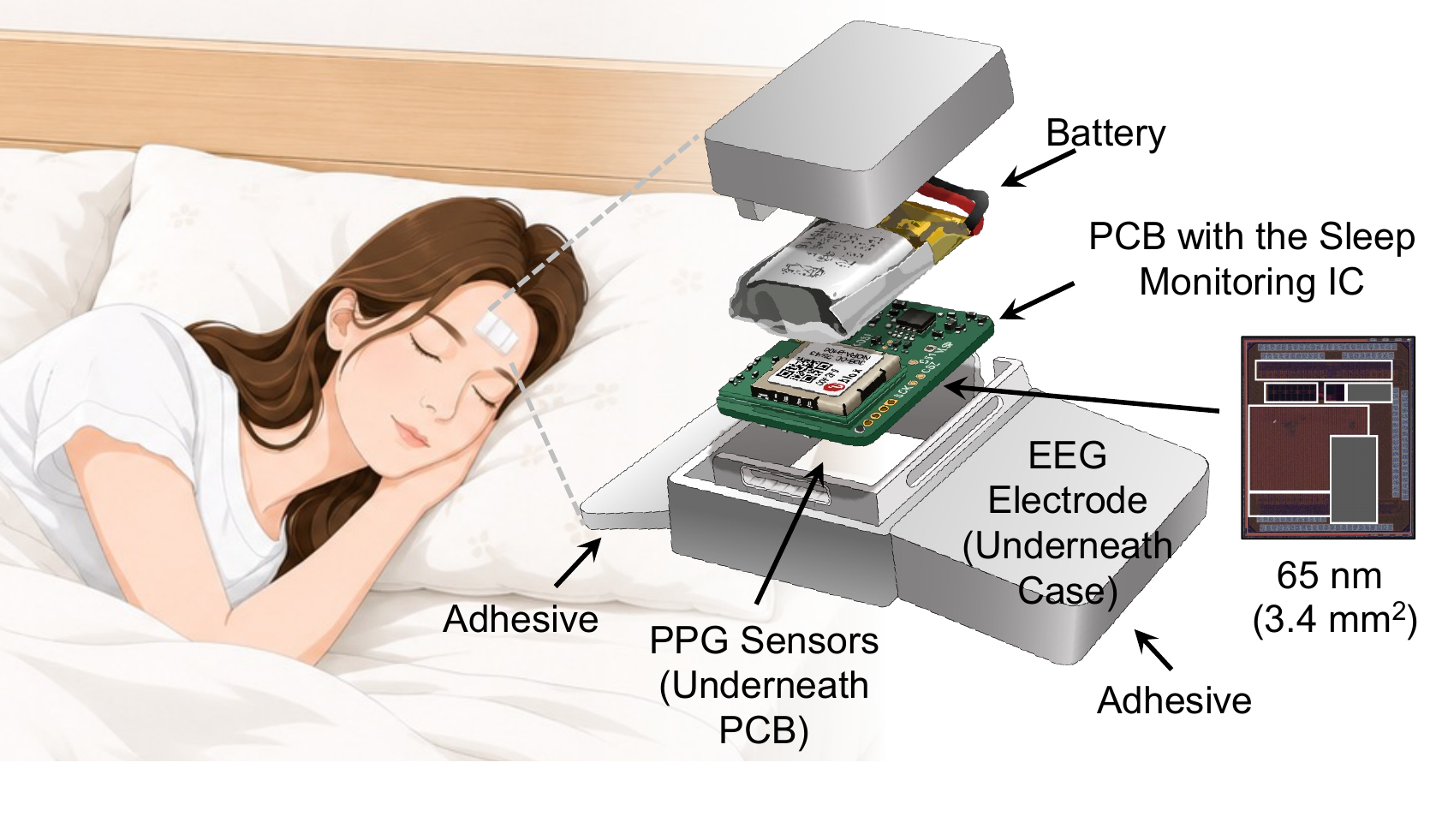} \vspace{-12mm}
    \caption{Conceptual illustration of the operational principle and high-level block diagram of the developed sleep monitoring device.} \vspace{-3mm}
    \label{fig:intro}
\end{figure}

Current sleep studies rely on laboratory polysomnography (PSG), which is costly and impractical for longitudinal therapeutic use~\cite{mogavero2025}. Practical sleep modulation requires a miniature home-use wearable capable of continuous biosignal acquisition and real-time DL-based sleep staging~\cite{lee2025miniature}. EEG provides the neural information needed for sleep staging and phase detection, while PPG contributes complementary cardiovascular features~\cite{birrer2024}. Implementing these functions within the constraints of a battery-powered wearable exceeds the capabilities of general-purpose hardware, motivating a custom IC. Yet, few ICs have been reported for sleep monitoring, highlighting a gap between neuroscientific advances and deployable systems.

This paper presents a 65\,nm sleep monitoring IC, integrating a chopper-stabilized EEG front-end with 0.9\,$\mu$V input-referred noise, a PPG sensor achieving 95.9\,dB dynamic range, and a mixed-precision DL accelerator delivering a peak efficiency of 6.42\,TOPS/W. A custom lightweight sleep-staging model, MS-EEGNet, is developed with mixed-precision quantization, employing 2-, 4-, 8-, and 16-bit representations across different network layers. The fabricated IC is integrated into a compact adhesive forehead-worn wearable (Fig.~\ref{fig:intro}). The device has been successfully validated in overnight operation on two subjects, demonstrating distinct sleep-stage patterns. MS-EEGNet achieves average deep-sleep detection sensitivities of 91.9\,\% on the public MASS dataset~\cite{oreilly2014mass} under 31-fold cross-validation and 95.59\,\% across four overnight recordings collected from two subjects using the developed devices.

\section{Circuits and DL Model Design}\label{sec:sys}

The developed sleep monitoring device consists of the custom IC, EEG electrodes, a PPG sensor comprising an LED and a photodiode, and supporting electronics. The custom IC is organized into two sub-systems: a multi-modal neural interface integrating a chopper-stabilized EEG amplifier and a PPG front end, and a digital sub-system incorporating a DL accelerator PE array and the control module. The supporting electronics include a dual-core microcontroller (nRF5340, Nordic Semiconductor) with integrated Bluetooth, handling IC configuration, model storage, and wireless communication.

\subsection{Analog Sub-System for Multi-Modal Neural Interfacing}
\begin{figure}[!ht]
    \centering
    \includegraphics[width=\linewidth]{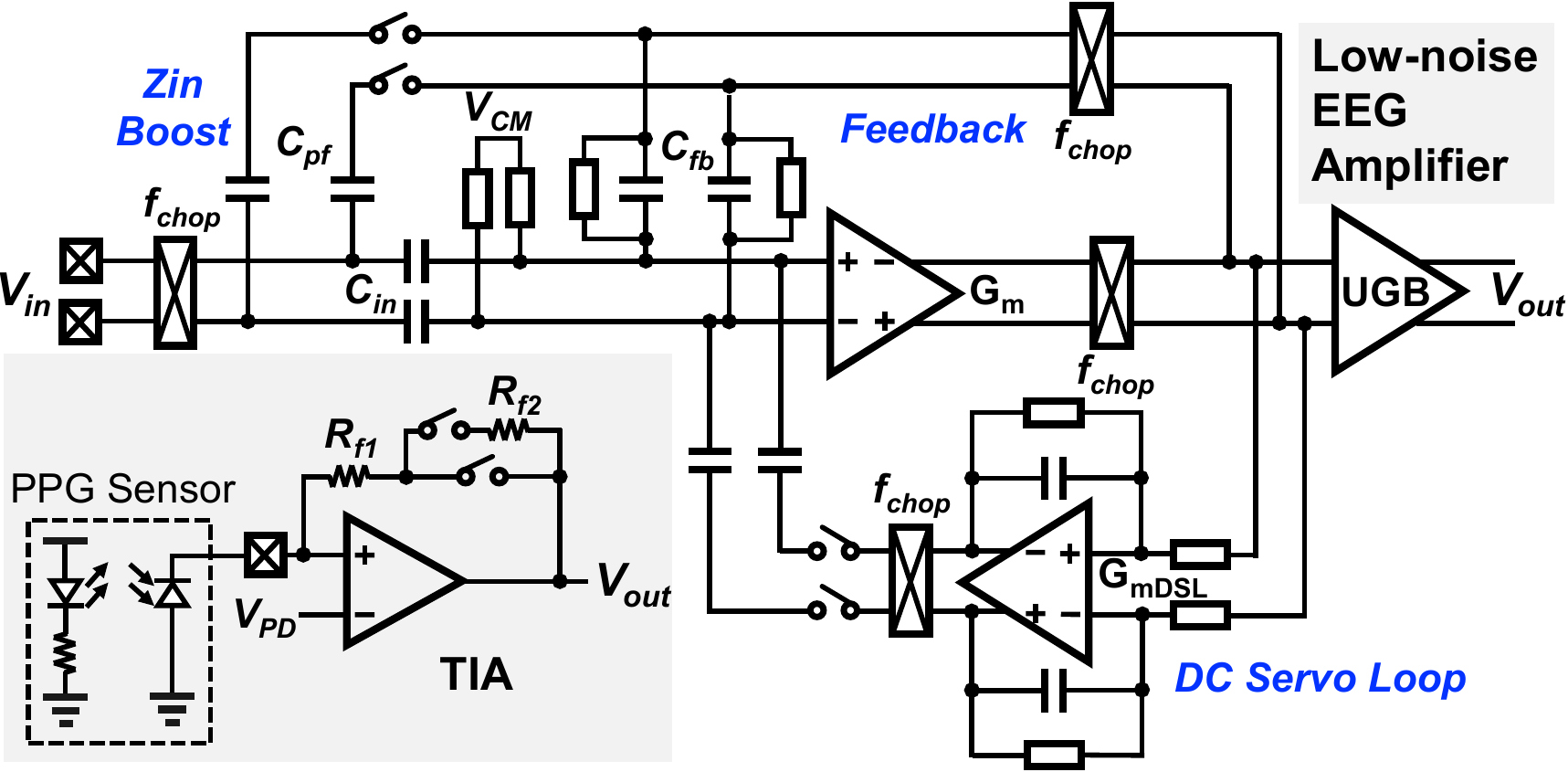} \vspace{-6mm}
    \caption{Circuit schematics of the chopper-stabilized EEG amplifier and the TIA for PPG readout.}
    \label{fig:afe}
\end{figure}

The core circuit schematics of the neural interface sub-system are shown in Fig.~\ref{fig:afe}.
The chopper amplifier uses a single-stage folded-cascode OTA in a capacitive-feedback configuration. The input and feedback capacitors are 5 pF and 50\,fF, respectively, setting the closed-loop gain to 40\,dB. Choppers are placed around the OTA to reduce input-referred offset and flicker noise.
A capacitive positive-feedback loop enhances the input impedance seen by the electrodes.
A DC servo loop cancels slow electrode-induced offset, preventing saturation of the high-gain EEG path. A pseudo-differential unity-gain buffer is added after the EEG amplifier to drive the following ADC stage.
For PPG sensing, the photodiode current is converted to voltage by a transimpedance amplifier (TIA), which consists of a single-ended folded-cascode OTA with resistive feedback. The feedback resistor $R_f$ sets the transimpedance gain and is selected to provide sufficient sensitivity to the pulsatile PPG current while maintaining output headroom for the DC photo current from tissue absorption and background light.

\vspace{-3mm}

\subsection{Digital Sub-System for DL Acceleration}
\begin{figure}[!t]
    \centering
    \includegraphics[width=\linewidth]{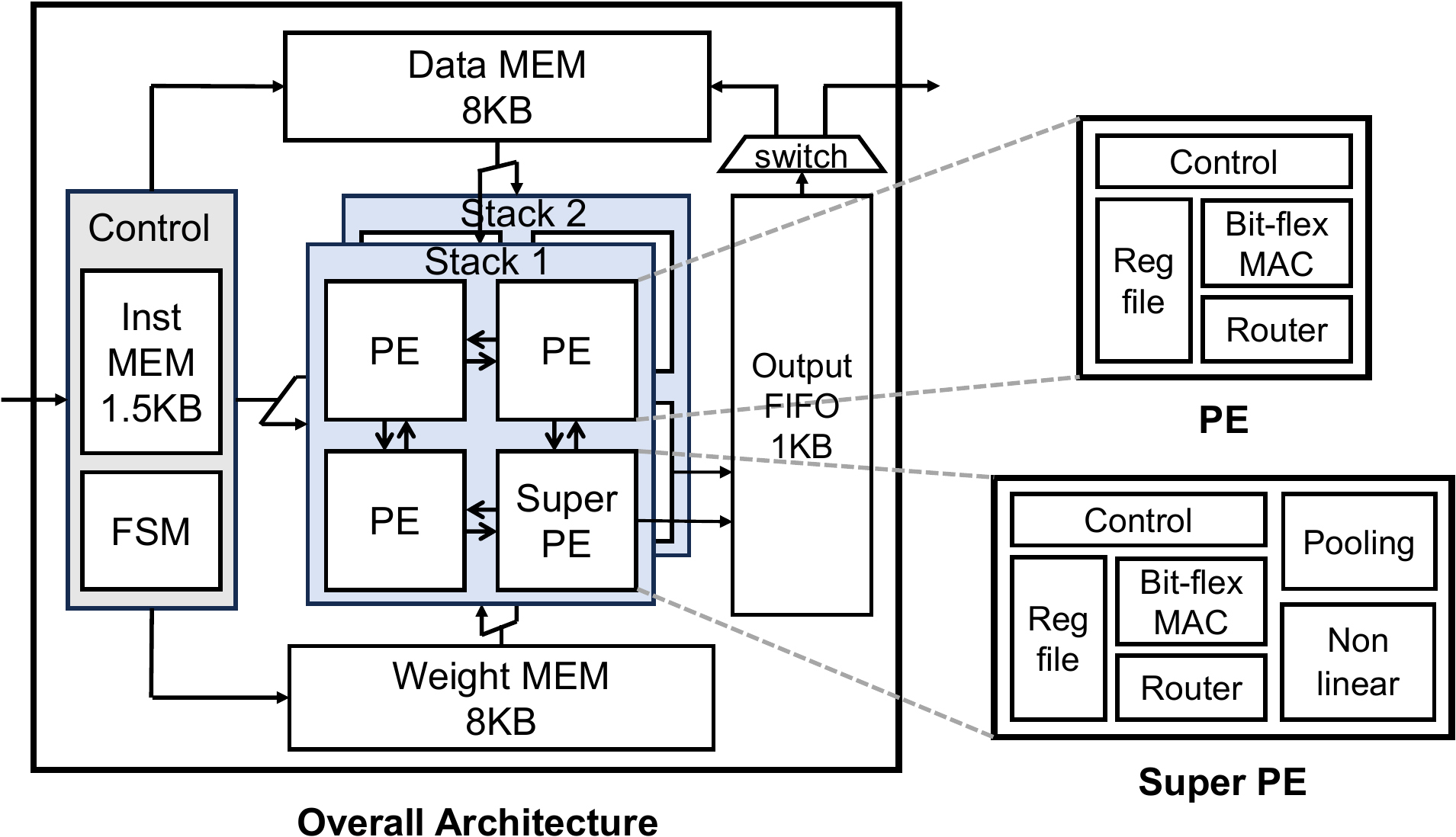} \vspace{-6mm}
    \caption{Architecture of the mixed-precision DL accelerator and a zoom-in view of the PE.}\vspace{-4mm}
    \label{fig:accelerator}
\end{figure}

Fig.~\ref{fig:accelerator} illustrates the architecture of the DL accelerator. The design integrates a two-stack processing-element array, dedicated on-chip memories, an output FIFO, and a centralized controller. The controller comprises a 1.5\,KB instruction memory and a finite-state machine (FSM), which coordinate the operation of the accelerator and manage data transfers. The 8\,KB weight memory stores model parameters, while the 8\,KB data memory holds both input activations and intermediate results. Computed results are temporarily buffered in a 1\,KB output FIFO, from which they can either be written back to the data memory for subsequent processing or transferred outside the accelerator as final outputs.

The compute core is organized into two stacks of processing elements (PEs), each containing three standard PEs and one enhanced PE. Neighboring PEs are interconnected to support local data exchange and intermediate-result reuse. Each standard PE consists of a local control unit, a register file, a bit-flexible multiply-accumulate (MAC) unit, and a router for intra-array communication. The bit-flexible MAC supports 2-, 4-, 8-, and 16-bit fixed-point multiplications by dynamically configuring its sub-multiplier structure according to the target precision.
The enhanced PE extends the standard PE structure by incorporating dedicated pooling and nonlinear-function modules for activations.

This two-stack organization improves hardware utilization by confining the dedicated pooling and nonlinear-function modules to only one PE within each stack, rather than duplicating them across all PEs. At the same time, the two PE stacks can receive data from memory concurrently and operate in parallel independently, enabling higher processing throughput.

\subsection{DL Model and Mixed-Precision Quantization Strategy}

\begin{figure}[!ht]
    \centering
    \includegraphics[width=\linewidth]{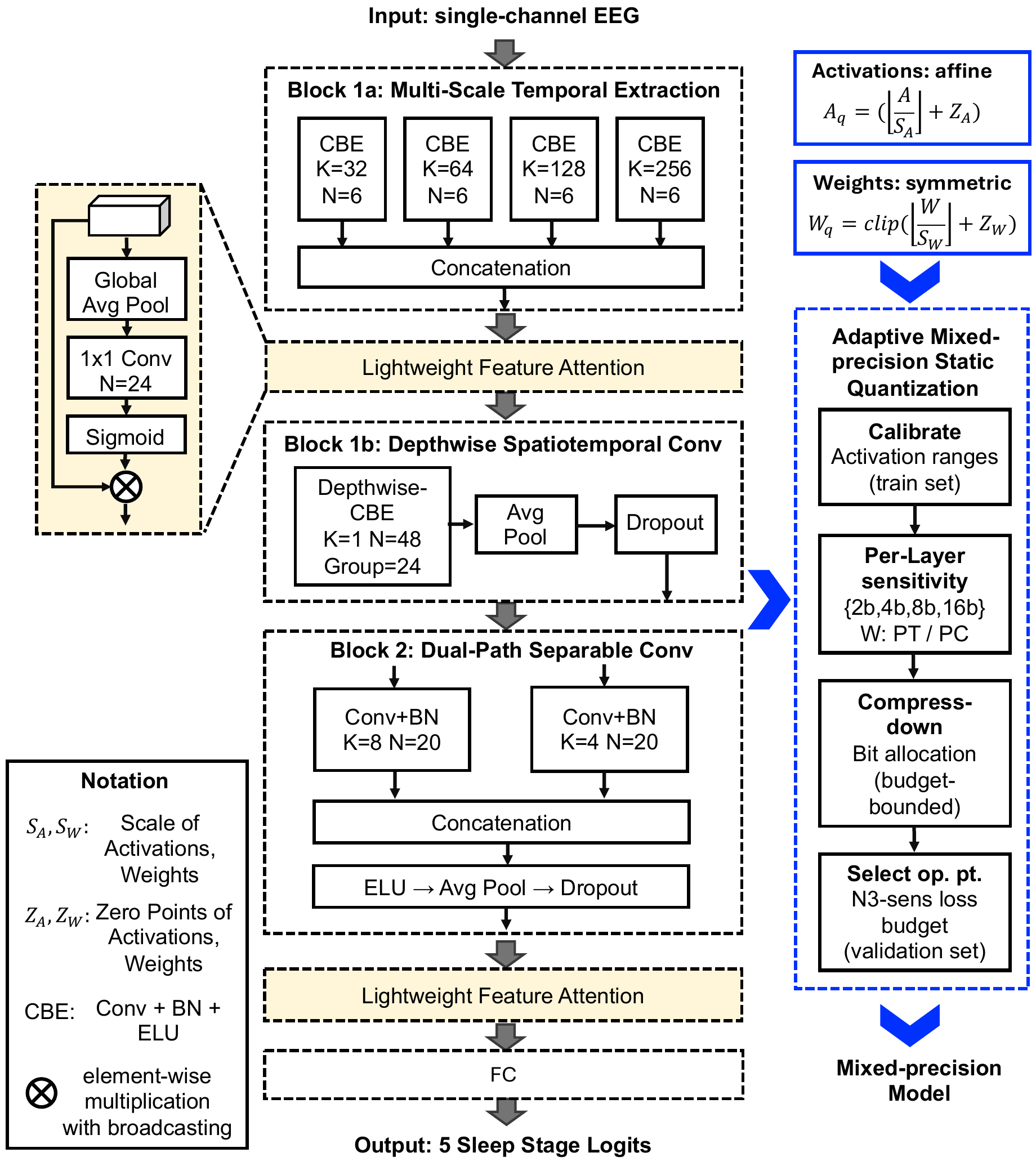} \vspace{-6mm}
    \caption{Architecture of the proposed MS-EEGNet for single-channel sleep staging and its per-layer mixed-precision quantization strategy.} \vspace{-4mm}
    \label{fig:model}
\end{figure}

A lightweight multi-scale CNN derived from EEGNet~\cite{lawhern2018eegnet}, referred to as  MS-EEGNet, is developed in this work for sleep staging (Fig.~\ref{fig:model}). MS-EEGNet takes a single-channel EEG input and uses four parallel temporal convolution branches to capture sleep-related rhythms across frequencies.
These feature maps are concatenated and refined by a channel-attention block. A depthwise convolution then learns per-channel spatial filters. This is followed by a dual-path separable-convolution stage and a second attention block. Finally, a fully connected classifier predicts one of five sleep stages (Wake, N1, N2, N3, or REM)~\cite{ngo2013}.
The model contains only 76.1\,k weights at 66.8\,MMAC per epoch, making it well suited for edge inference.

To further enhance efficiency, we designed an adaptive per-layer mixed-precision post-training static quantization scheme over 2-, 4-, 8-, and 16-bit representations supported by the DL accelerator. Weights are quantized with symmetric scaling (per-tensor or per-channel), and activations with per-tensor affine scaling whose ranges are calibrated on the training set.
The accuracy-optimized quantized models achieve 4.5--4.7$\times$ compression compared to the floating-point baseline while maintaining performance.

\section{Experimental Results}\label{sec:exp}

\begin{figure}[!b]
    \centering \vspace{-5mm}
    \includegraphics[width=\linewidth]{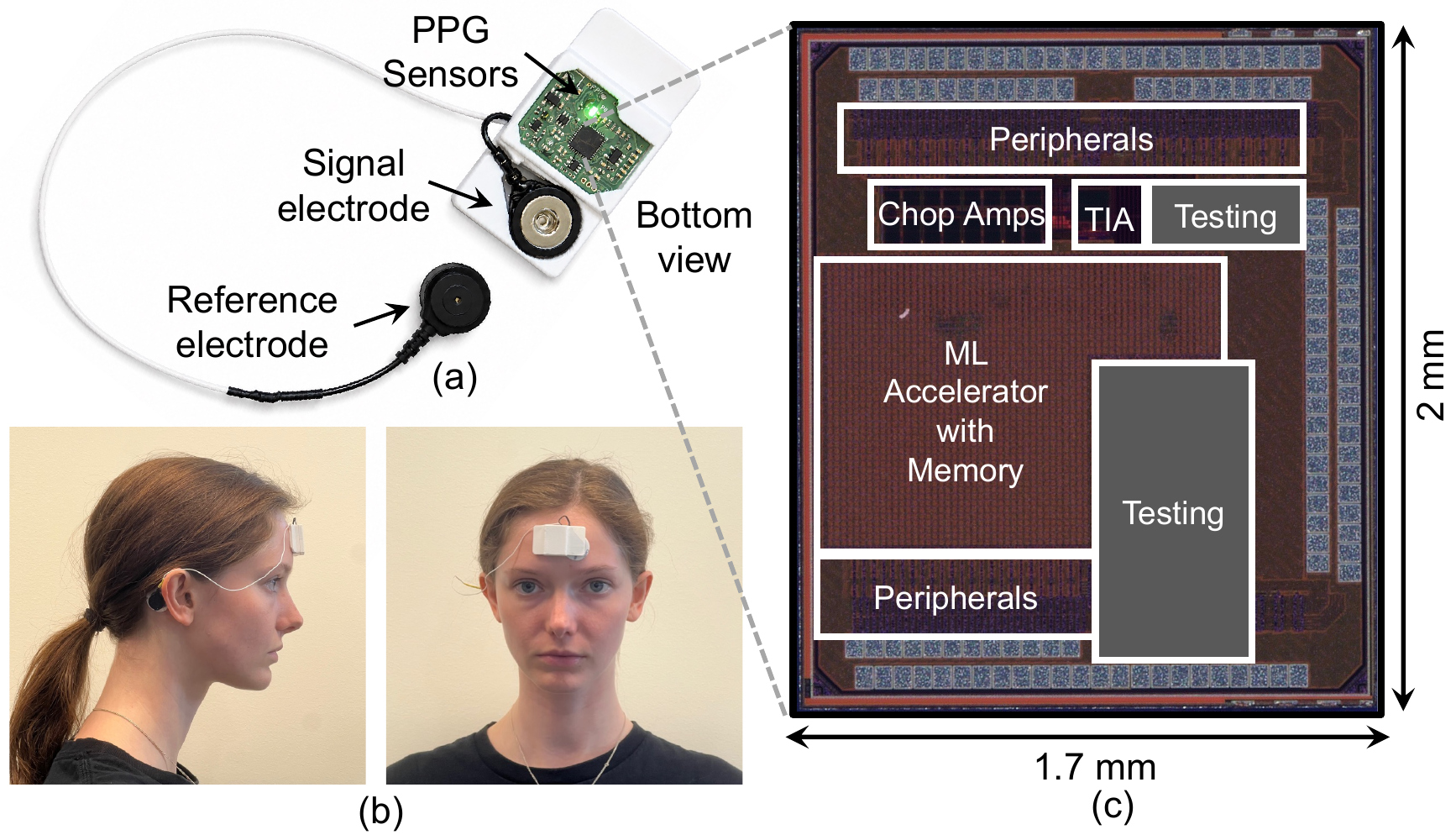} \vspace{-7mm}
    \caption{(a) Bottom-view photograph of the assembled device. (b) A participant wearing the device. (c) Micrograph of the fabricated chip.}
    \label{fig:device}
\end{figure}

A micrograph of the fabricated chip is shown in Fig.~\ref{fig:device}.
The IC was assembled into a miniature 3D-printed wearable. A bottom opening is aligned to the LED and photodiode for direct forehead PPG sensing. The module is attached to skin using a gel EEG electrode on one side with foam adhesive on the other side for support. A separate reference electrode is connected by wire and placed onto the mastoid. The assembled device measures 48.3$\times$27.4$\times$12.7\,mm and weighs 13.2\,g, supporting over 7\,hours of recording and wireless streaming, enabling comfortable overnight operation.

\begin{figure}[!ht]
    \centering \vspace{-3mm}
    \includegraphics[width=.98\linewidth]{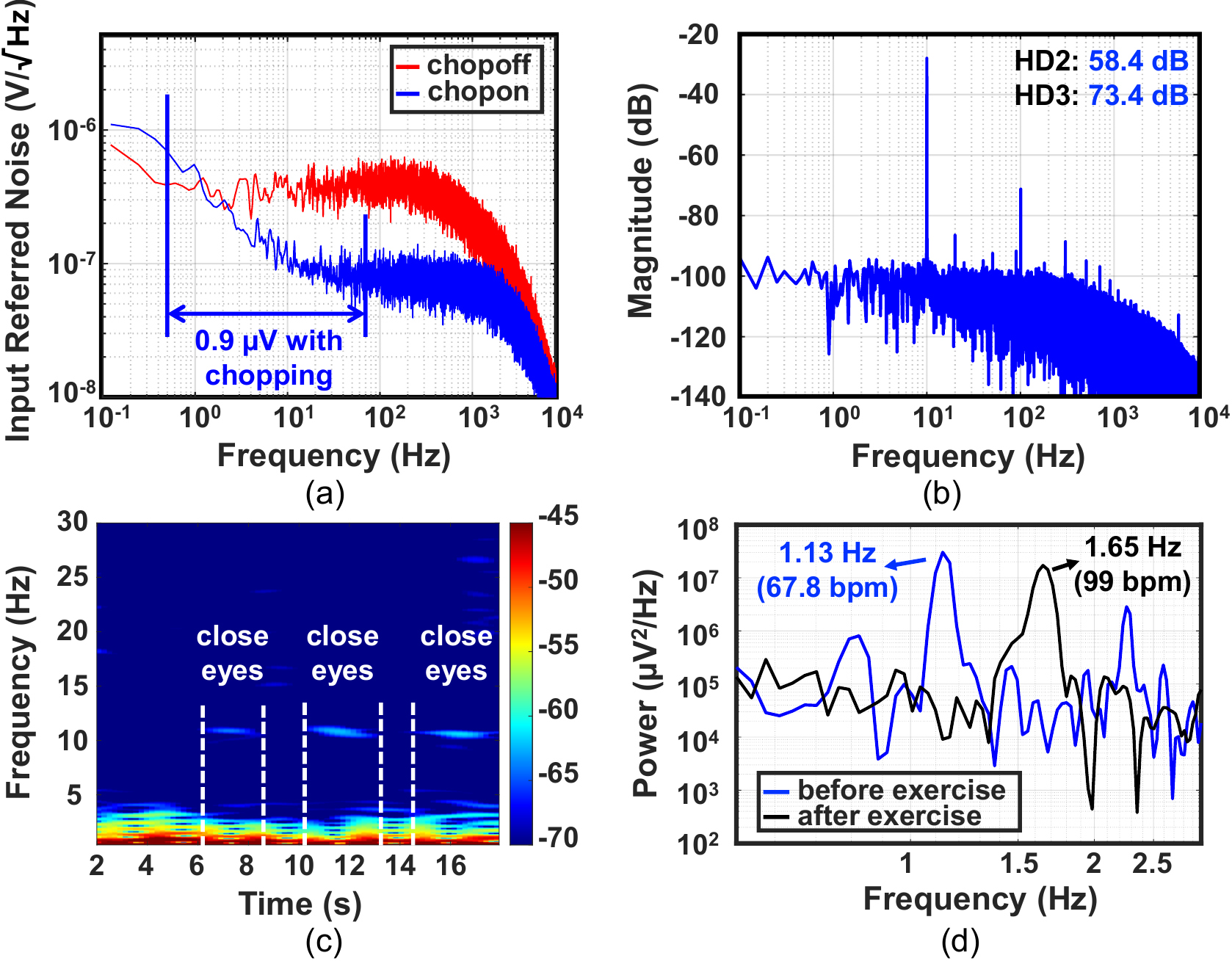} \vspace{-3mm}
    \caption{Measured (a) noise and (b) linearity of the chopper amplifier. (c) Recorded EEG during an open- and closed-eye test. (d) Measured PPG response before and after exercise, showing a heart-rate increase from 67.8 to 99\,bpm.}
    \label{fig:meas_Yuhan_EEG}
\end{figure}

Fig.~\ref{fig:meas_Yuhan_EEG} shows the measurement results of the multi-modal neural interface. The chopper amplifier achieves an input-referred noise of 0.9\,$\mu$Vrms over 0.5-70\,Hz, including an output buffer. With a 10\,Hz, 2\,mVpp input signal, the amplifier achieves an SFDR of 58.4\,dB. Open- and closed-eye testing showed a pronounced increase in alpha activity with a peak near 12\,Hz during eye closure, validating the IC’s ability to capture expected forehead EEG responses. The TIA achieves a dynamic range of 95.9\,dB over a 0.5–20\,Hz bandwidth with a setting of 1\,M$\Omega$ feedback resistance. Finger PPG signals were recorded before and after exercise using the on-board green LED with a 525\,nm dominant wavelength and photodiode. The corresponding PSDs show a clear increase in heart rate from 67.8\,bpm to 99\,bpm after exercise.

\begin{figure}[!h]
    \centering \vspace{-3mm}
    \includegraphics[width=\linewidth]{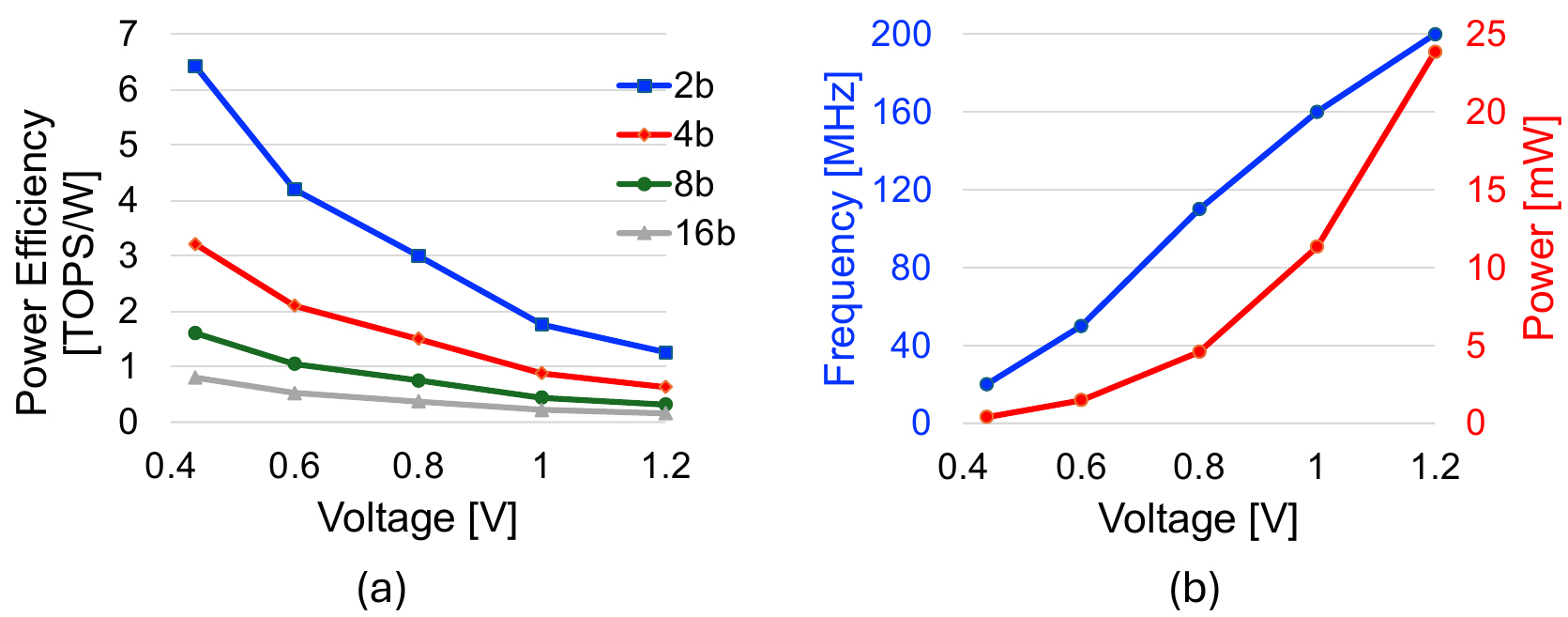} \vspace{-7mm}
    \caption{ (a) Measured peak power efficiency of the PE array across different bit widths. (b) Measured performance under voltage-frequency scaling.}
    \label{fig:meas_Xinyu_bench}
\end{figure}

The power efficiency of the DL accelerator is first characterized under different supply voltages and clock frequencies, as shown in Fig.~\ref{fig:meas_Xinyu_bench}.
The 2-bit mode consistently achieves the highest efficiency, with a peak value of 6.42\,TOPS/W at 0.44\,V and 20\,MHz.
Across a 0.44–1.2\,V supply range, the maximum operating frequency scales from 20\,MHz to 200\,MHz, while power increases from 0.39\,mW to 23.85\,mW.

The MS-EEGNet was first trained and evaluated on the MASS-SS3 dataset using 31-fold leave-two-subjects-out cross-validation under a strict subject-independent protocol.
Since the N3 stage is the primary target for real-time sleep modulation, two operating points are produced, one optimized for overall five-class accuracy and the other for N3 sensitivity.
The average results across 31 folds are summarized in Table~\ref{tab:prior}.
The floating-point (FP32) version of the overall accuracy-optimized MS-EEGNet achieves 84.8\,\% accuracy, 0.841 macro-F1, 85.9\,\% N3 sensitivity, and 97.4\,\% N3 specificity with a 297\,KB model. Using the proposed per-layer mixed-precision quantization, this configuration reduces average weight precision to 6.7–7.1 bits and activations to 12–13 bits, shrinking the model to 63–66\,KB (4.5–4.7$\times$ smaller) and lowering BitOPs by 12.6–13.3$\times$ while maintaining baseline performance (84.9–85.0\,\% accuracy, 0.841–0.842 macro-F1). Sensitivity analysis shows that weights can be aggressively quantized with minimal accuracy loss, whereas activations require higher precision, leading the search to prioritize low-bit weights. The alternative N3-optimized operating point preserves accuracy within 1\,\% while increasing N3 sensitivity to 91.9\,\%, compressing the model to 100–103\,KB and reducing BitOPs by 11$\times$. Overall, the quantized MS-EEGNet achieves state-of-the-art N3 detection performance while remaining orders of magnitude smaller than networks such as DeepSleepNet (98.8\,MB)~\cite{supratak2017deepsleepnet} and TinySleepNet (5.2\,MB)~\cite{supratak2020tinysleepnet}.
\begin{table}[!t]
\centering
\caption{Sleep Staging Performance of the Developed MS-EEGNet}
\vspace{-3pt}
\label{tab:prior}
\setlength{\tabcolsep}{3pt}\footnotesize
\resizebox{\columnwidth}{!}{
\begin{tabular}{l c c c c c c c}
\toprule
\textbf{Work / Scheme} & \textbf{W/A (bit)} & \textbf{Acc} & \textbf{Macro-F1} & \textbf{N3 Se.} & \textbf{N3 Sp.} & \textbf{Size} & \textbf{BitOPs}\,$\downarrow$\\
\midrule
DeepSleepNet~\cite{supratak2017deepsleepnet}  & 32/32 & 0.862 & 0.817 & --    & --    & 98.8\,MB & --\\
TinySleepNet~\cite{supratak2020tinysleepnet}  & 32/32 & \textbf{0.875} & 0.832 & --    & --    & 5.2\,MB  & --\\
BioCAS'19~\cite{zamin2019single}              & 32/32 & 0.855 & --    & 0.836 & --    & --       & --\\

\midrule
\multicolumn{8}{c}{\textit{This work --- accuracy-optimized checkpoints}}\\
FP32 baseline    & 32/32     & 0.848          & 0.841          & 0.859 & 0.974          & 297\,KB         & 1.0$\times$\\
Mixed PTQ (PT)   & \textbf{6.7/12.3}  & 0.850 & \textbf{0.842} & 0.844 & \textbf{0.978} & \textbf{63\,KB} & 12.6$\times$\\
Mixed PTQ (PC)   & 7.1/12.7  & 0.849          & 0.841          & 0.857 & 0.976          & 66\,KB          & \textbf{13.3$\times$}\\
\midrule
\multicolumn{8}{c}{\textit{This work --- N3-sensitivity-optimized checkpoints}}\\
FP32 baseline    & 32/32     & 0.789 & 0.775 & 0.906          & 0.958 & 297\,KB & 1.0$\times$\\
Mixed PTQ (PT)   & 10.7/13.4 & 0.789 & 0.772 & \textbf{0.919} & 0.951 & 100\,KB & 11.0$\times$\\
Mixed PTQ (PC)   & 11.1/13.5 & 0.788 & 0.770 & 0.916          & 0.953 & 103\,KB & 11.0$\times$\\
\bottomrule
\end{tabular}
}
\\[2pt]
\raggedright
{\fontsize{6.2pt}{7.2pt}\selectfont
Results are reported as mean values over 31-fold CV on MASS-SS3, except for BioCAS'19~\cite{zamin2019single}, which was evaluated on an in-house dataset.
Best among this work's checkpoints per block in \textbf{bold}.\\

PT/PC\,=\,per-tensor/per-channel weight scaling; W/A\,=\,mean weight/activation bit-width. \\
BitOPs\,=\,bit-operation count, i.e., MACs weighted by the product of their operand bit-widths. \\
}
\vspace{-6mm}
\end{table}

\begin{figure}[!b]
    \centering \vspace{-5mm}
    \includegraphics[width=\linewidth]{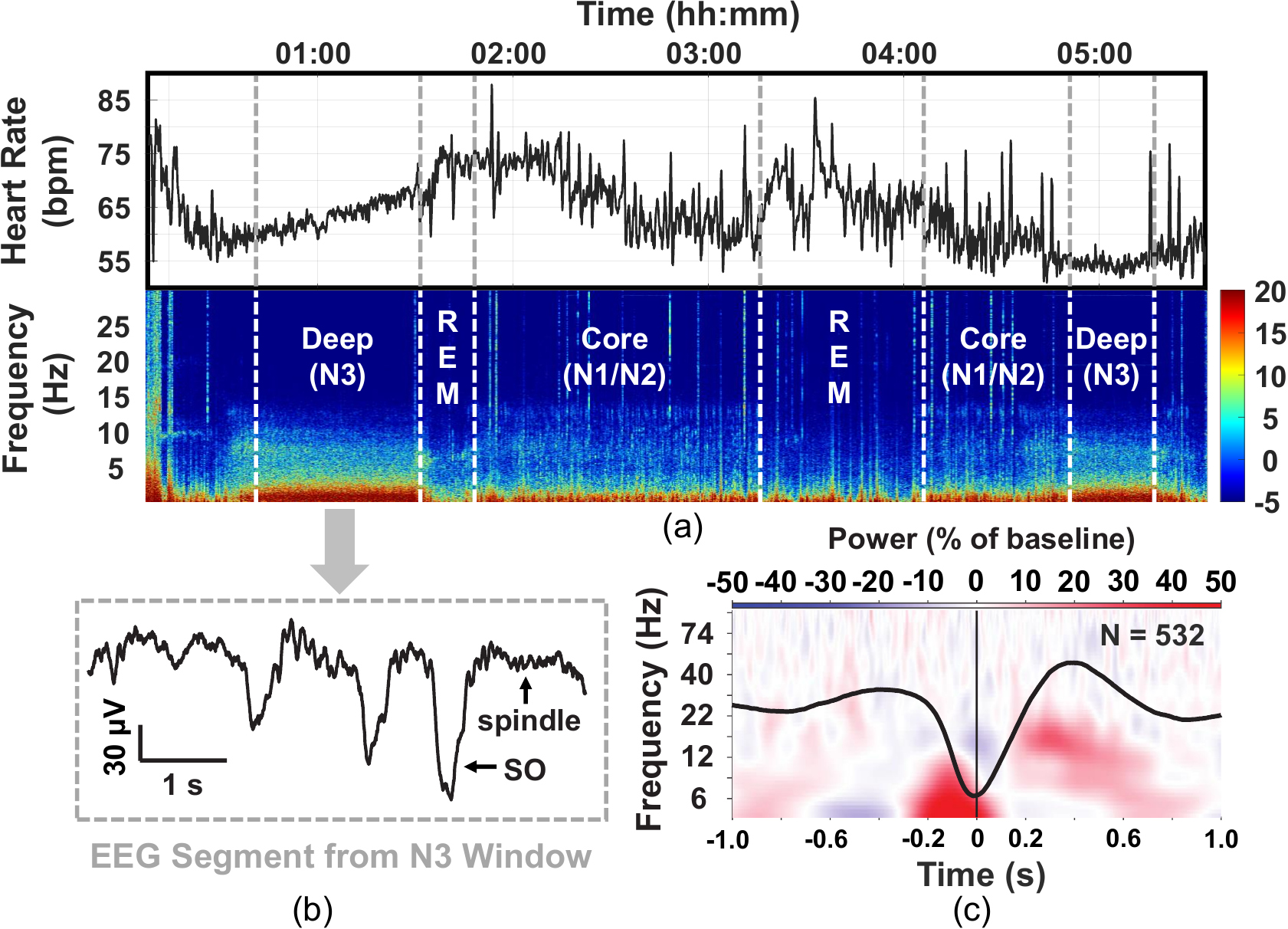} \vspace{-6mm}
    \caption{(a) Measured overnight PPG-derived heart-rate and EEG spectrogram using the custom IC. (b) EEG segment during N3. (c) Time-frequency analysis showing coupled SOs and sleep spindles.}
    \label{fig:overnight}
\end{figure}
Overnight recordings in healthy human subjects were conducted under REB protocol \#00048381.
Fig.~\ref{fig:overnight}(a) shows overnight forehead EEG and PPG recordings from the IC, clearly showing sleep-stage-dependent physiological patterns. N3 is characterized by prominent SWA and lower, more stable heart rates, whereas N1 and N2 show reduced SWA power and increased heart-rate variability, demonstrating reliable overnight physiological monitoring. During N3, prominent slow oscillations (SO, 1\,Hz) and sleep spindles (13\,Hz) were observed, with spindles occurring near the SO peak (Fig.~\ref{fig:overnight}(b)). The average trough-triggered scalogram of N=532 detected SOs confirms strong SO–spindle coupling (Fig.~\ref{fig:overnight}(c)).

To assess deployment performance, the N3-optimized MS-EEGNet was evaluated on four overnight recordings from two subjects (two nights each) acquired with the custom IC. Without retraining, the model transferred well from the public MASS dataset to the private recordings, achieving 94.73\,\% N3 sensitivity and 91.40\,\% specificity on average, while the quantized model closely matched FP32 performance with 95.59\,\% sensitivity and 90.76\,\% specificity, demonstrating robust deep-sleep detection in real-world overnight recordings.

\begin{table}[!t]
\centering
\caption{N3-detection Performance on Recordings from Custom ICs}
\vspace{-3pt}
\label{tab:overnight}
\setlength{\tabcolsep}{4pt}\scriptsize
\begin{tabular}{c c c c c c}
\toprule
\multirow{2}{*}{\textbf{Night}} & \multirow{2}{*}{\textbf{Subject}} & \multicolumn{2}{c}{\textbf{FP32 Model}} & \multicolumn{2}{c}{\textbf{Quantized Model}}\\
\cmidrule(lr){3-4}\cmidrule(lr){5-6}
 & & \textbf{N3 Se.} & \textbf{N3 Sp.} & \textbf{N3 Se.} & \textbf{N3 Sp.}\\
\midrule
1 & S1  & 1.000  & 0.9530 & 1.000  & 0.9505\\
2 & S2  & 1.000  & 0.9010 & 1.000  & 0.8975\\
3 & S1  & 0.9839 & 0.9271 & 0.9839 & 0.9160\\
4 & S2  & 0.8053 & 0.8750 & 0.8398 & 0.8664\\
\midrule
Average & --  & 0.9473 & 0.9140 & 0.9559 & 0.9076 \\
\bottomrule
\end{tabular} \\

\vspace{-5mm}
\end{table}

\begin{table}[!h]
\centering \vspace{-4mm}
\caption{Comparison with State-of-the-art Sleep Modulation Works}
\vspace{-6pt}
\label{tab:comparison}
\setlength{\tabcolsep}{4pt}\footnotesize
\resizebox{\columnwidth}{!}{
\begin{tabular}{c c c c c c}
\toprule
 & \textbf{This work}
 & \makecell{{VLSI~'26}\\\cite{xu2026inear}}
 & \makecell{{NEJ~'26}\\\cite{robitaille2026sleepvit}}
 & \makecell{{ISCAS~'23}\\\cite{sun2023design}}
 & \makecell{{TCAS-II~'22}\\\cite{liao2022sleepNet}} \\
\midrule
Process          & 65\,nm             & 65\,nm       & 65\,nm (Sim) & FPGA     &  Snapdragon\\
EEG Amp          & 0.9\,$\mu$V        & 0.65\,$\mu$V & --           & --      & --\\
PPG Sensor       & \textbf{95.9\,dB}        & --           & --           & --      & --\\
Overnight Exp.  & \textbf{Yes}       & No           & No           & No       & No\\
DL Model      & \makecell{MS-\\EEGNet}          & \makecell{CNN+\\LSTM}     & \makecell{Trans-\\former}  & \makecell{CNN+\\LSTM} & CNN\\

\makecell{N3 Sens.\\ (Public)}    & \makecell{91.9\,\% \\{MASS-SS3}}      & \makecell{98.3\,\% \\{MASS-SS3}}  & \makecell{62.92\,\% \\ {MASS-SS3}}           & --      & \makecell{89.0\,\% \\Sleep-edf}   \\
\makecell{N3 Sens.\\ (Private)}    & 95.59\,\%     & --  & --           & --      & --\\
\makecell{PE\\Efficiency}    & \textbf{\makecell{6.42\\TOPS/W}}      & \makecell{0.635\\TOPS/W}  & --           & --      & --\\
\bottomrule
\end{tabular}
}
\end{table}

\vspace{-2mm}
\section{Conclusion}\label{sec:conclusion}

This paper presents a 65\,nm sleep monitoring IC integrating multi-modal sensing with a mixed-precision DL accelerator for wearable overnight sleep monitoring. The developed MS-EEGNet and mixed-precision quantization enable accurate N3 detection with substantially reduced model size and computational cost. The fabricated IC achieves 0.9\,$\mu$V EEG noise, 95.9\,dB PPG dynamic range, and 6.42\,TOPS/W peak accelerator efficiency, while demonstrating robust overnight operation. The quantized MS-EEGNet achieves 95.59\,\% N3 sensitivity and 90.76\,\% specificity on the custom recordings.

\clearpage
\bibliographystyle{IEEEtran}
\bibliography{ref}

\end{document}